# Post-quantum cryptography (PQC) in higher education: quantum security awareness, threat perception and anxiety among campus IT and cybersecurity leaders

**Brady D. Lund, Andrew Holmes, Bryan Anderson, Hector Valdes, Lalitha Nallamothula, and Hsia-Ching Chang**

*Department of Information Science, University of North Texas, Denton, Texas, USA*

# Abstract

This study examines post-quantum cryptography (PQC) awareness, threat perception and anxiety among higher education IT and cybersecurity leaders, whose understanding shapes institutional preparation for quantum cybersecurity risks. Semi-structured interviews with 13 leaders at US colleges and universities, conducted in Summer 2026, were analyzed using inductive thematic analysis. A ten-item state anxiety measure adapted from the State-Trait Anxiety Inventory was summarized descriptively. Knowledge of PQC was thin, and where leaders described how they learned about it, the sources were informal. While leaders did not deny the quantum threat to public-key cryptography, some questioned its relevance or urgency for their institutions. Anxiety was low to moderate ($M = 1.97$ on a four-point scale), with uncertainty outweighing fear. Awareness of National Institute of Standards and Technology standards and federal directives was limited and sometimes imprecise. Higher education needs trusted, neutral, plain-language quantum-safe guidance. Training should emphasize clear next steps rather than alarm. The study addresses a gap in empirical evidence on how higher education leaders understand and feel about PQC, interpreted through institutional theory, technology adoption research and technology threat avoidance theory. The findings suggest a possible boundary condition for that theory when threats are invisible and may never produce an observable incident.

# Introduction

Advances in quantum computing threaten the public-key cryptography that protects most digital communication, identity systems, and stored data, and post-quantum cryptography (PQC), also called quantum-safe or quantum-resistant cryptography, is the primary response. A sufficiently large quantum computer could break the RSA and elliptic curve systems on which current security depends (Shor, 1997), and because adversaries can collect encrypted data now and decrypt it later, the risk extends to information that must stay confidential for years, not only to a future attack (Mosca, 2018). The response is no longer hypothetical: the National Institute of Standards and Technology (NIST) published its first PQC standards in 2024 (NIST, 2024a, 2024b, 2024c), and federal agencies now face mandated migration timelines (Office of Management and Budget, 2026; The White House, 2026). Higher education is especially exposed, because universities hold student records, health and research data, and intellectual property for long periods. Whether these institutions act, however, depends heavily on higher education IT and cybersecurity leaders who must recognize the threat, understand the standards, and make the case for investment. How well these leaders understand post-quantum cryptography, and how seriously they regard the quantum threat, is therefore a central question for quantum cybersecurity in the sector. Federal agencies and major technology firms renewed their calls for rapid PQC adoption in December 2026 (Chan, 2026), which adds urgency to that question.

Yet little empirical research has examined what these leaders know or believe. This exploratory interview study of 13 IT and cybersecurity leaders at U.S. colleges and universities examines their familiarity with post-quantum cryptography and related standards, their perceptions of the quantum threat to their institutions, and their anxiety about it. The findings offer a baseline that institutions, professional associations, and policymakers can use to plan training and communication as migration deadlines approach. The same interviews also inform a companion paper on institutional readiness, governance, and barriers to adoption (in preparation); this paper focuses on leaders' individual awareness, perceptions, and feelings, not on the design or security of cryptographic algorithms.

The interview protocol was loosely guided by institutional theory (Scott, 2005) and technology adoption and use theory as applied to cyber-infrastructure (Kim and Crowston, 2011) and addressed four research questions. Technology threat avoidance theory (Liang and Xue, 2009) was not used to design the protocol; it is used in the Discussion as an additional lens for interpreting the results and for considering whether the theory fits threats of this kind.

RQ1. How familiar are higher education IT and cybersecurity leaders with post-quantum cryptography, and how did they come to learn about it?

RQ2. How do these leaders characterize the threat that quantum computing poses to their institutions' data and systems?

RQ3. How much anxiety do these leaders report when thinking about quantum threats?

RQ4. How aware are these leaders of NIST's post-quantum standards and related federal directives, and how has that awareness shaped their thinking?

# Literature Review

## *Quantum Computing and the Threat to Public-Key Cryptography*

Quantum computing harnesses superposition, entanglement, and interference to solve certain classes of problems far more efficiently than classical machines (Lund and Shahriar, 2025). Its significance for cybersecurity traces to two algorithms from the mid-1990s. Shor (1997) showed that a sufficiently large quantum computer could factor integers and compute discrete logarithms in polynomial time, which would break RSA, Diffie-Hellman, and elliptic curve cryptography (ECC), the public-key systems that secure most internet traffic, digital signatures, and identity infrastructure. Grover (1996) described a quadratic speedup for unstructured search, which weakens but does not break symmetric ciphers and hash functions; doubling key lengths is generally considered an adequate countermeasure (Bernstein and Lange, 2017). The asymmetry between these two results explains why the quantum threat is concentrated on public-key cryptography.

Such a machine does not yet exist, and when it will remains contested. Even so, estimates of the hardware needed to break RSA-2048 have fallen by more than an order of magnitude through algorithmic improvements (Gidney, 2025), and expert surveys now assign meaningful probability to a cryptographically relevant quantum computer (CRQC) within 15 years (Mosca and Piani, 2026). For organizations that hold data for long periods, the practical question is therefore not whether quantum computing will affect cryptography but whether they will be ready when it does.

## *Post-Quantum Cryptography and Cybersecurity Threats*

The most immediate quantum-related threat is not a future attack but a present one. In a “harvest now, decrypt later” (HNDL) strategy, adversaries intercept and store encrypted traffic today with the expectation of decrypting it once a CRQC becomes available (Mosca, 2018). U.S. federal agencies have warned that any data requiring confidentiality beyond the arrival of such a machine is already exposed to this risk, and they urge organizations to begin quantum-readiness planning now rather than wait for the threat to materialize (Cybersecurity and Infrastructure Security Agency (CISA) *et al.*, 2023). Digital signatures face a different but equally serious threat: once ECC and RSA signatures can be forged, attackers could impersonate users, servers, and software publishers, undermining authentication and software update integrity (Babbush *et al.*, 2026).

Post-quantum cryptography (PQC) addresses these threats by replacing vulnerable public-key algorithms with schemes based on mathematical problems, such as those involving lattices, hash functions, and error-correcting codes, that are believed to resist both classical and quantum attack (Bernstein and Lange, 2017). Unlike quantum key distribution, PQC runs on existing classical hardware and networks, which makes it the practical path for most organizations. After an eight-year public competition, the National Institute of Standards and Technology (NIST) published its first three PQC standards in August 2024: ML-KEM for key establishment (NIST, 2024a), and ML-DSA (NIST, 2024b) and SLH-DSA (NIST, 2024c) for digital signatures. Federal policy has also moved from guidance toward mandate, including requirements for federal agencies to plan for and carry out migration (The White House, 2022; Office of Management and Budget, 2026), with Executive Order 14412 setting 2030 and 2031 targets for high-value federal systems (The White House, 2026). None of these instruments names colleges and universities; their likely reach into higher education is through federal contracts, vendors, and research sponsors.

The policy landscape also shifted after this study’s data collection. In early December 2026, the U.S. government, through the National Security Agency and partner agencies, called for organizations to adopt the latest security standards, citing recent discoveries by leading AI companies that affect some encryption in current use, and major technology firms publicly backed the call (Chan, 2026). A separate assessment from the National Security Agency, the Office of the National Cyber Director and the Cybersecurity and Infrastructure Security Agency said these advances did not yet pose an immediate and widespread threat, and U.S. and British authorities set a goal of quantum-resistant encryption by the start of 2031, aimed mainly at large organizations with high-value data and critical infrastructure operators (Chan, 2026). As with earlier mandates, the call does not single out colleges and universities.

### *Practitioner Awareness and the Theoretical Lens*

Industry research suggests that awareness of the quantum threat is now widespread but does not translate into action. A Ponemon Institute study of 2,176 IT and IT security professionals involved in enterprise public key infrastructure across nine countries found that 61% planned to migrate to PQC within five years, yet only 41% were currently preparing, and 51% reported no clear ownership of the transition (Ponemon Institute, 2024). A mixed-methods study for the UK government, combining 21 interviews with senior IT and security managers, regulators, and academics and a screened survey of 52 respondents, reached a similar conclusion. Most participants understood the harvest-now-decrypt-later threat, and about half expected it to materialize within ten years. Many organizations nonetheless treated PQC as a lower priority than more immediate cyber risks (Cambridge Consultants, 2025). These cross-industry findings are not higher education data, but they illustrate an awareness-action gap that technology threat avoidance theory (discussed below) attributes to weak coping appraisal. These studies draw mainly on commercial, financial, and critical-infrastructure organizations, and none examines higher education or asks leaders how they came to know about the threat or how they characterize it.

Two perspectives help explain why awareness and perception may vary across such leaders. Institutional theory holds that organizational behavior is shaped by regulative, normative, and cultural-cognitive elements: formal rules and mandates, professional norms and obligations, and shared understandings of what is taken for granted (Scott, 2005). Information security scholarship has applied this view to security adoption, treating security management as an administrative innovation whose uptake depends on institutional pressures alongside economic considerations and organizational capability (Hsu *et al.*, 2012). For PQC, federal directives and NIST standards are regulative signals, peer networks and professional associations are normative channels, and leaders' own interpretations of the threat reflect cultural-cognitive framing. Research on technology adoption and use, reviewed for cyber-infrastructure by Kim and Crowston (2011), adds individual-level constructs such as perceived usefulness, social influence, and affective response. These bear on how leaders learn about an emerging technology and how they feel about it. Together, the two perspectives point to what leaders know, where that knowledge comes from, and how they react to it, which are the questions this study asks.

A third, individual-level perspective, technology threat avoidance theory (TTAT), explains how people appraise and respond to a security threat. Liang and Xue (2009) proposed that people appraise the threat (its perceived susceptibility and severity) and the available safeguard (its perceived effectiveness, its cost, and their own self-efficacy). They then either act to avoid the threat or, when no safeguard seems workable, cope emotionally through responses such as denial or wishful thinking. TTAT was developed to explain how people avoid a threat before it becomes an incident, not how they react during or after one, but recent work has extended it to employee learning after a cyberattack. In interviews with six employees of a large manufacturing company that had experienced a severe attack, most had judged an attack very unlikely beforehand. Those who then used problem-focused coping reported better learning outcomes than those who used emotion-focused coping, and prior cybersecurity awareness was linked to coping style (Leirmo and Mugurusi, 2026a). A follow-up study of the same case proposed that knowledge of the incident response plan, peer communication about cybersecurity and self-efficacy may promote problem-focused coping (Leirmo and Mugurusi, 2026b). Christiansen *et al.* (2023) applied TTAT to PQC, pairing it with a group-level governance theory. In their account, the distant quantum threat lowers perceived susceptibility, while scarce skills and unclear ownership weaken coping appraisal. TTAT did not shape the interview protocol, but it offers a way to interpret leaders' perceptions and feelings, and it is used for that purpose in the Discussion.

### *The Present Study*

Universities hold data with long confidentiality lifetimes, including education records protected under the Family Educational Rights and Privacy Act (1974), student records, health and human-subjects research data, intellectual property, and controlled federally sponsored research, all of which are attractive HNDL targets. Health cohorts, genomic repositories, export-controlled research, and alumni records can stay sensitive for decades. The threat also has an authenticity side: forged signatures could undermine software updates, certificates, and identities (Csenkey and Bindel, 2023).

Yet little empirical research has examined how aware higher education IT and cybersecurity leaders are of PQC, how they perceive the quantum threat, how they feel about it, or whether they know of the standards and mandates that now apply to them. This study addresses that gap through interviews with 13 higher education IT and cybersecurity leaders.

## Methods

This study utilized a qualitative, exploratory design with semi-structured interviews. The design of these interviews allowed for a consistent set of core topics across participants while leaving room to follow unexpected but relevant threads that emerged. The design was selected due to the lack of prior empirical work in this area, where the goal was to understand how higher education cybersecurity practitioners perceive an emerging threat rather than to test hypotheses.

Participants consisted of IT and cybersecurity professionals at U.S.-based institutions of higher education. Purposive sampling was used to ensure that various institution types, enrollment sizes, geographic regions, and targeted roles in institutional cybersecurity (e.g., chief information officers, chief information security officers, IT directors, system administrators) were represented.

Participants were recruited directly through email addresses collected from colleges and universities' public-facing websites. Participant demographics for the study are described in the results section that follows.

Before each interview, participants completed a brief questionnaire on their role, years of experience, institution type and enrollment, and self-rated familiarity with quantum computing. Familiarity was rated on a four-point scale (1 = not familiar at all, 4 = quite familiar) across four aspects: quantum computing as a general concept, its technical aspects, its significance as a cybersecurity threat, and its significance as a threat within higher education.

The protocol drew on two theoretical perspectives as sensitizing frameworks rather than as hypotheses to be tested. Institutional theory (Scott, 2005) informed the questions about awareness of NIST standards and federal directives (regulative), how participants learned about post-quantum cryptography (normative and cultural-cognitive influences, such as professional networks and vendors), and how they described the quantum threat (shared understandings of what counts as a risk). Technology adoption and use theory as applied to cyber-infrastructure (Kim and Crowston, 2011) informed the separate familiarity ratings and the state-anxiety measure, whose items were drawn from the State-Trait Anxiety Inventory. Theory shaped the instrument but not the analysis, which proceeded inductively. Technology threat avoidance theory (Liang and Xue, 2009) was introduced after data collection and is used only to interpret the findings in the Discussion.

Interviews were conducted via Zoom during Summer 2026 and recorded, with permission, for transcription and coding. The interview protocol consisted of 12 multi-part items across six sections. This paper reports on three of them:

- Awareness and understanding of post-quantum threats
- State anxiety related to quantum threats
- External pressures and the path forward

The open-ended questions in these sections (see Appendix) addressed:

- familiarity with post-quantum cryptography and how participants learned about it
- how participants describe the quantum threat to their institution
- awareness of NIST standards and federal directives

The state-anxiety section asked participants to rate how strongly they felt ten state-anxiety descriptors (e.g., calm, tense, frightened, confused) when thinking about quantum threats, from 1 (not at all) to 4 (very strongly). These items were adapted from the state subscale of the State-Trait Anxiety Inventory (Spielberger et al., 1983). Positively worded items (calm, secure, comfortable, steady) were reverse-scored, and a composite was computed as the mean of all ten items (possible range 1-4), with higher scores indicating greater state anxiety. Because the items were adapted, answered aloud and completed by a small sample, the composite and its internal consistency are reported descriptively. The interview closed with an invitation for additional comments or questions.

Recordings were transcribed and de-identified before analysis. Transcripts were analyzed using thematic analysis following Clarke and Braun's (2017) framework. Coding began inductively so that themes emerged from participants' own language. Themes were then refined through iterative discussion among the research team, with disagreements resolved by consensus, until the team agreed that the final themes represented the data. Because participants often raised several themes in a single response, themes are not mutually exclusive, and each theme was counted once per participant. Questionnaire ratings were summarized descriptively.

## Results

Thirteen people participated in an interview. Participants often raised more than one theme in a single response, so the counts in the figures reflect the number of participants who mentioned a theme rather than mutually exclusive categories, except where noted. Figure 1 assigns each participant to a single category. Participants are identified by number (P1-P13), and quotations are verbatim. The discussion below follows the structure of the interview protocol, moving from familiarity and threat perception, through state anxiety, to awareness of federal guidance and additional comments.

### *Participant Characteristics*

The sample consisted of senior, long-tenured IT and cybersecurity leaders from a range of institution types (Table I). Five participants were Chief Information Officers, six were IT directors, and the remainder were a chief information security officer and a network administrator. Participants brought a mean of 24 years of experience in IT or cybersecurity and 18 years in higher education. Research universities and community colleges were equally represented, and institutional size spanned small, medium, and large enrollments.

**Table I. Participant and institutional characteristics (N = 13)**

| Characteristic | n (%) |
| --- | --- |
| *Role* | |
| Chief Information Officer | 5 (38%) |
| IT Director | 6 (46%) |
| Chief Information Security Officer | 1 (8%) |
| Network Administrator | 1 (8%) |
| *Institution type* | |
| Research university | 5 (38%) |
| Community college | 5 (38%) |
| Regional or teaching-focused university | 2 (15%) |
| Liberal arts university | 1 (8%) |
| *Enrollment* | |
| Small (<5,000) | 5 (38%) |
| Medium (5,000–15,000) | 4 (31%) |
| Large (15,001–30,000) | 4 (31%) |
| *Experience (years)* | *Mean (median; range)* |
| In IT and/or cybersecurity | 24.0 (28; 3–45) |
| In higher education | 18.3 (20; 3–29) |

Self-rated familiarity with quantum computing was highest for the general concept ($M = 3.1$ on a four-point scale from not familiar at all to quite familiar) and lowest for its technical aspects ($M = 2.5$), with its significance as a cybersecurity threat ($M = 2.9$) and as a threat within higher education ($M = 2.6$) in between. Only one participant described themselves as quite familiar with the technical side, and two were not familiar with it at all.

### *Familiarity With Post-Quantum Cryptography*

Knowledge of post-quantum cryptography was thin across the sample (Figure 1). Nearly half of participants described only a baseline awareness with no direct experience, and most of the remainder had a conceptual, high-level understanding. Only one participant reported deep technical grounding, having taught information security for 25 years and “tracking the space closely in [their university's] steering committee” (P2). Where understanding existed, it had typically been acquired informally rather than through training. P9 explained, “I have learned about it by hearing others discuss it,” while P10 had followed the field for two decades through “reading articles, listening to podcasts, and speaking with colleagues.” For some participants, the topic had effectively not registered until this study. P4 said that it “really wasn't even a thing until I got the study invitation from you guys,” and P13 noted, “I had to Google it to answer this question, but it makes sense.” Vendors were also a prompt for awareness. For instance, P4 mentioned technical bulletins about encryption received from vendors as the only earlier signal.

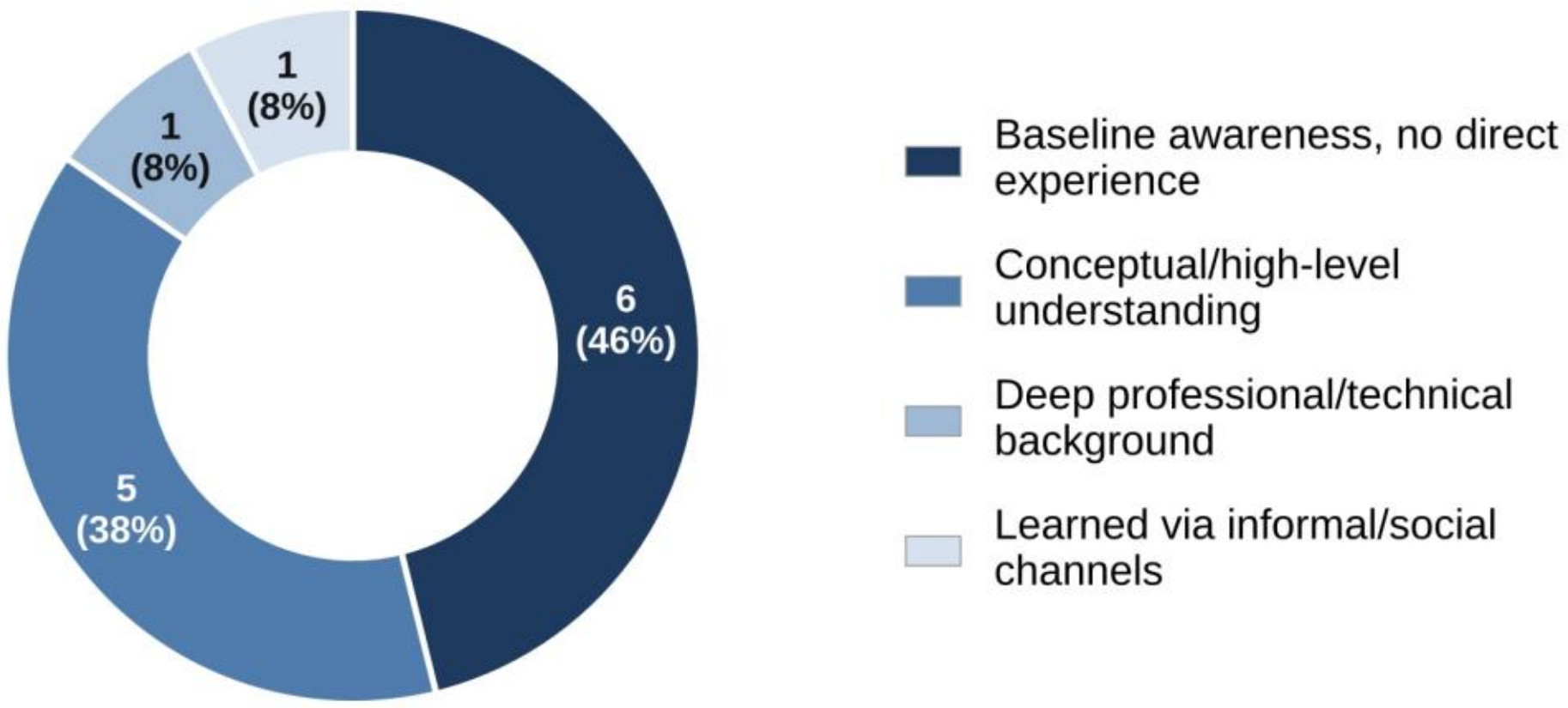

Figure 1. Familiarity with post-quantum cryptography (PQC) and how leaders learned about it

### *Perceptions of the Quantum Threat*

When asked to describe the threat in their own words, participants offered a broadly dispersed set of concerns, with no single framing dominating (Figure 2). Those who treated the threat as serious tended to anchor this perspective in the long lifespan of institutional data. P12 observed that “the harvest-now, decrypt-later risk is concerning because higher education retains sensitive information for long periods,” and P7 made the same point more directly: “anything retained is potentially subject to decryption.” Other participants framed the threat as a loss of control rather than a data-exposure problem. P3 worried that traditional controls would be undermined, noting that “the weakest link, the user - username, password, MFA is not going to be enough,” and P5 described relying on “procurement contracts and good vendors to protect us and so contract and prayer.”

A substantial minority of participants downplayed the threat altogether. These participants did not deny that quantum computing could break current encryption. Rather, they questioned whether it was the relevant risk for their institutions. P10 argued that “the threat is overblown” because attackers “still have phishing, ransomware, fraud, etc., all without quantum,” and P11 reasoned that practical quantum systems cost “many millions of dollars,” leaving nation-state actors as the only plausible concern “for quite some time.” A related, more resigned view tied the quantum threat to institutional size. As a mid-sized community college, P13 felt that quantum was no more concerning than any other well-resourced adversary, since “we don't stand as much of a chance as larger, more robust entities.” Taken together, these responses suggest that perceived urgency depends less on the technical facts of the threat than on how participants weigh it against the threats they already face.

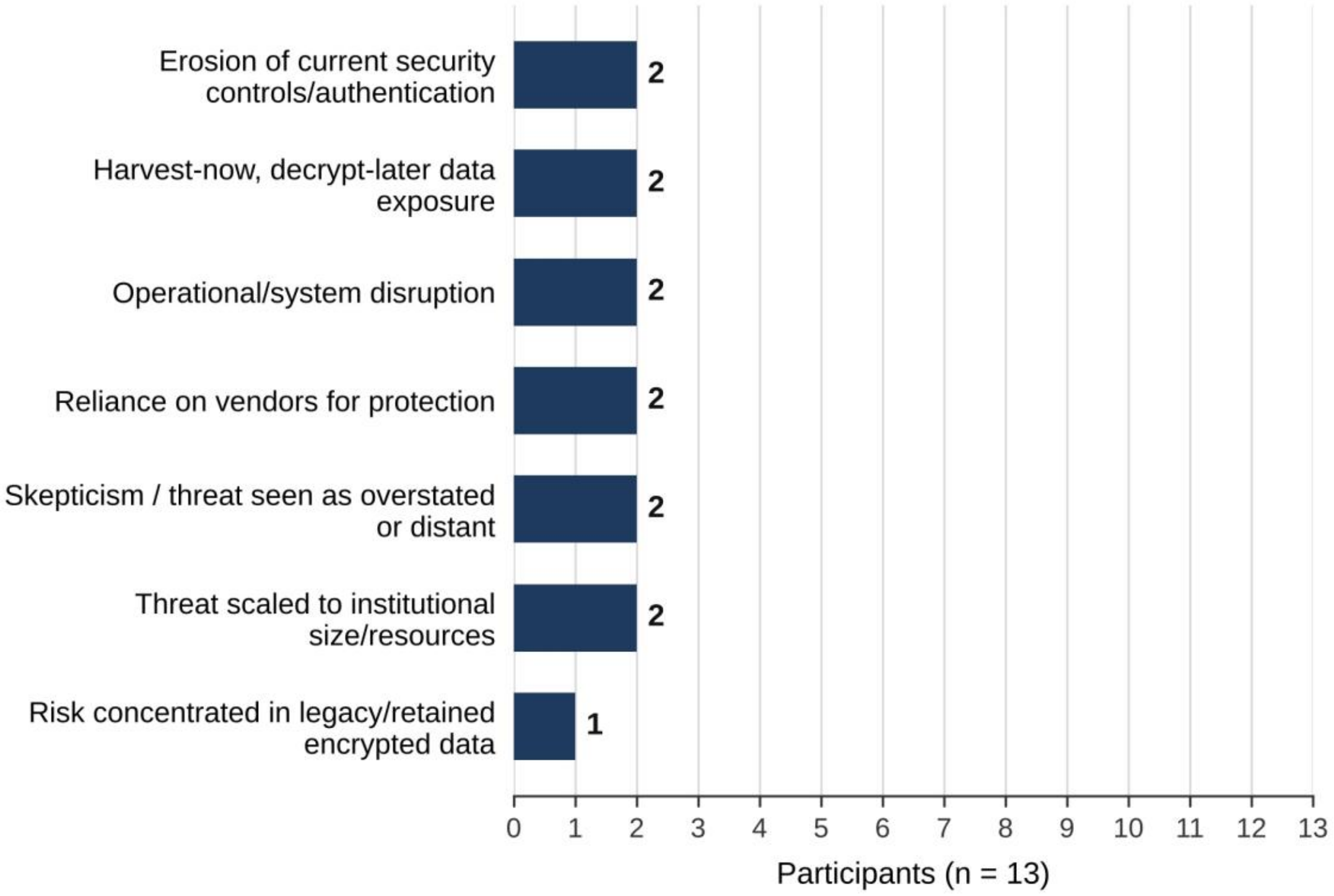

Figure 2. Higher education leaders’ perceptions of the quantum computing threat

### *State Anxiety About Quantum Threats*

Participants reported low to moderate state anxiety when thinking about quantum threats (Table II). On the four-point scale, the composite averaged 1.97 ($SD = 0.49$, range = 1.10-2.70), below the scale midpoint of 2.5. Ratings on the anxiety-related items were low. All 13 participants answered “not at all” for feeling upset, 11 did so for feeling frightened, and 12 rated feeling tense as 1 or 2. Nervousness ($M = 2.00$, $SD = 1.00$), indecision ($M = 2.00$, $SD = 1.08$), and confusion ($M = 2.00$, $SD = 0.82$) were somewhat higher and varied more across participants, with four to five participants rating each at 3 or above. Ratings on the calm-related items were moderate: participants felt calm ($M = 2.69$) and steady ($M = 2.65$) more than comfortable ($M = 2.46$) or secure ($M = 2.31$). Overall, the pattern is one of uncertainty more than fear, as participants were rarely frightened or upset but were more likely to report nervousness, indecision, or confusion.

**Table II. State anxiety ratings when thinking about quantum threats (N = 13)**

| Item | M | SD | Rated 3 or 4, n (%) |
| --- | --- | --- | --- |
| *Anxiety-related items* | | | |
| I feel nervous | 2.00 | 1.00 | 4 (31%) |
| I feel indecisive | 2.00 | 1.08 | 5 (38%) |
| I feel confused | 2.00 | 0.82 | 4 (31%) |
| I feel tense | 1.62 | 0.65 | 1 (8%) |
| I feel frightened | 1.15 | 0.38 | 0 (0%) |
| I feel upset | 1.00 | 0.00 | 0 (0%) |
| *Calm-related items (reverse-scored for composite)* | | | |
| I feel calm | 2.69 | 0.75 | 9 (69%) |
| I feel steady | 2.65 | 0.75 | 6 (46%) |
| I feel comfortable | 2.46 | 0.78 | 4 (31%) |
| I feel secure | 2.31 | 0.75 | 4 (31%) |
| **Composite (10 items)** | **1.97** | **0.49** | **–** |

### *Awareness of NIST Standards and Federal Directives*

Awareness of NIST's post-quantum standards and related federal directives was limited and, in several cases, imprecise (Figure 3). Roughly equal numbers of participants reported no awareness or only a general awareness without detail, as P3 expressed it: “I'm aware of it, but I am not informed about it. I've seen it out there, and I've seen vendors quote it.” Some conflated post-quantum work with other compliance efforts. P5 described progress toward NIST 800-171, and P13 reported being “a NIST-aligned organization” while having been unaware of its post-quantum content. Where awareness did exist, it was often tied to something that prompted action. The federal executive order had generated campus discussions about readiness, with P10 considering whether the institution might lead as “an R1 institution,” and P12 reported that the finalization of the first NIST standards “has made the issue feel less theoretical and reinforced the need to begin inventorying systems.” P7 saw standards primarily as an enabler for vendors: “The moment there's a standard we can adopt; it makes it a lot easier for vendors to provide their services.”

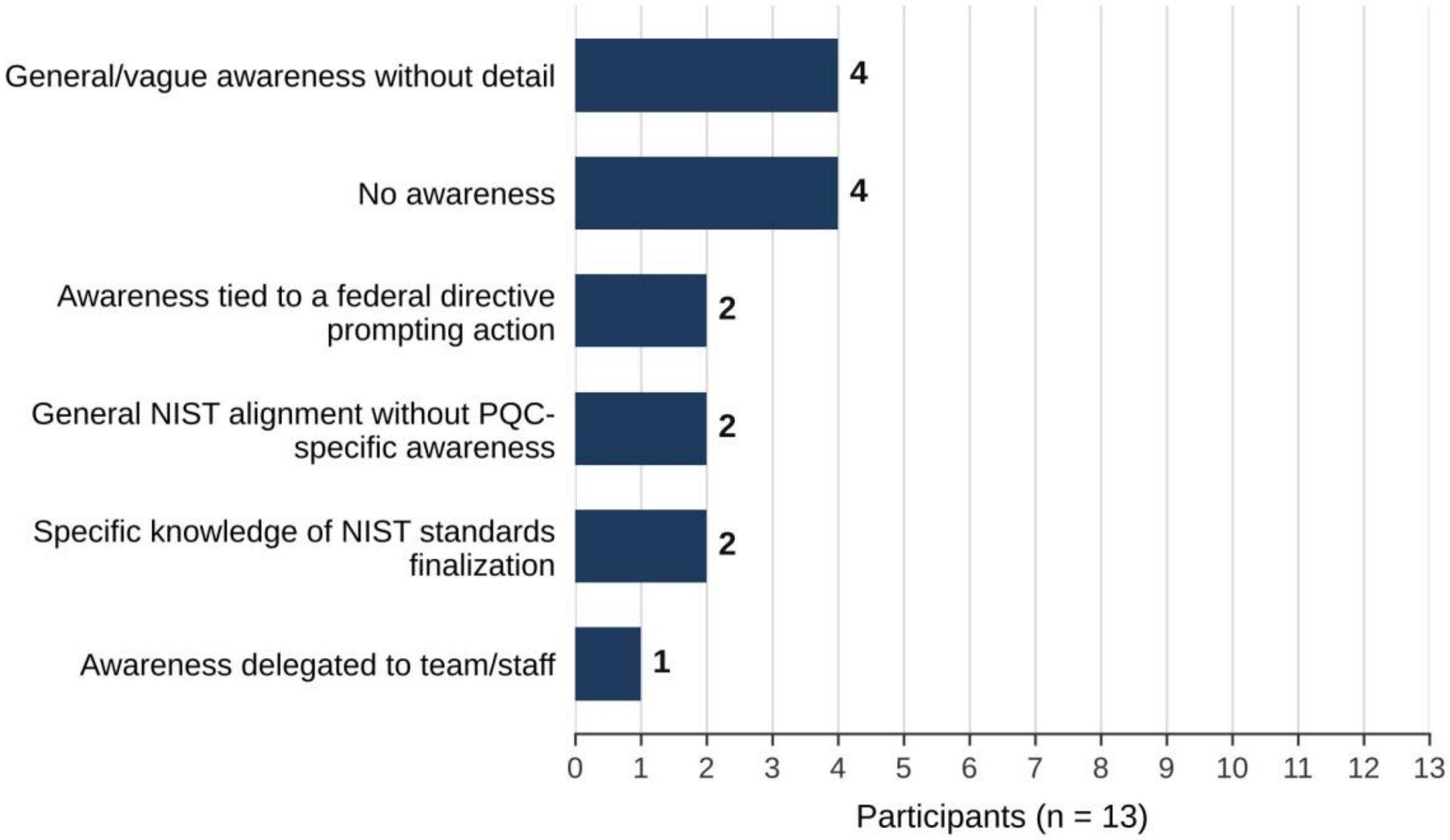

Figure 3. Awareness of NIST post-quantum cryptography standards and federal directives

### *Additional Comments*

Closing comments were brief, and about half of the participants had nothing to add (Figure 4). Those who did largely returned to two tensions that ran through the interviews. The first was how soon the threat would materialize, expressed as curiosity (“How close is the event horizon?” P5) and as skepticism. P9, who has a computer science background, remained doubtful that it would scale, noting that experts “today still say it's 10 years out,” while P10 reported that “we haven't begun strategizing.” One participant also raised state-level policy as a constraint on institutional action. The second was whether early awareness is worth building despite low urgency. P11 answered in the affirmative: “cryptographic transitions take years to complete,” so beginning “with awareness now would reduce the likelihood of being forced into a rushed transition later.” P8 similarly urged that “we should know more before it is too late,” and P3 closed by calling for information from “a non-partial third party.”

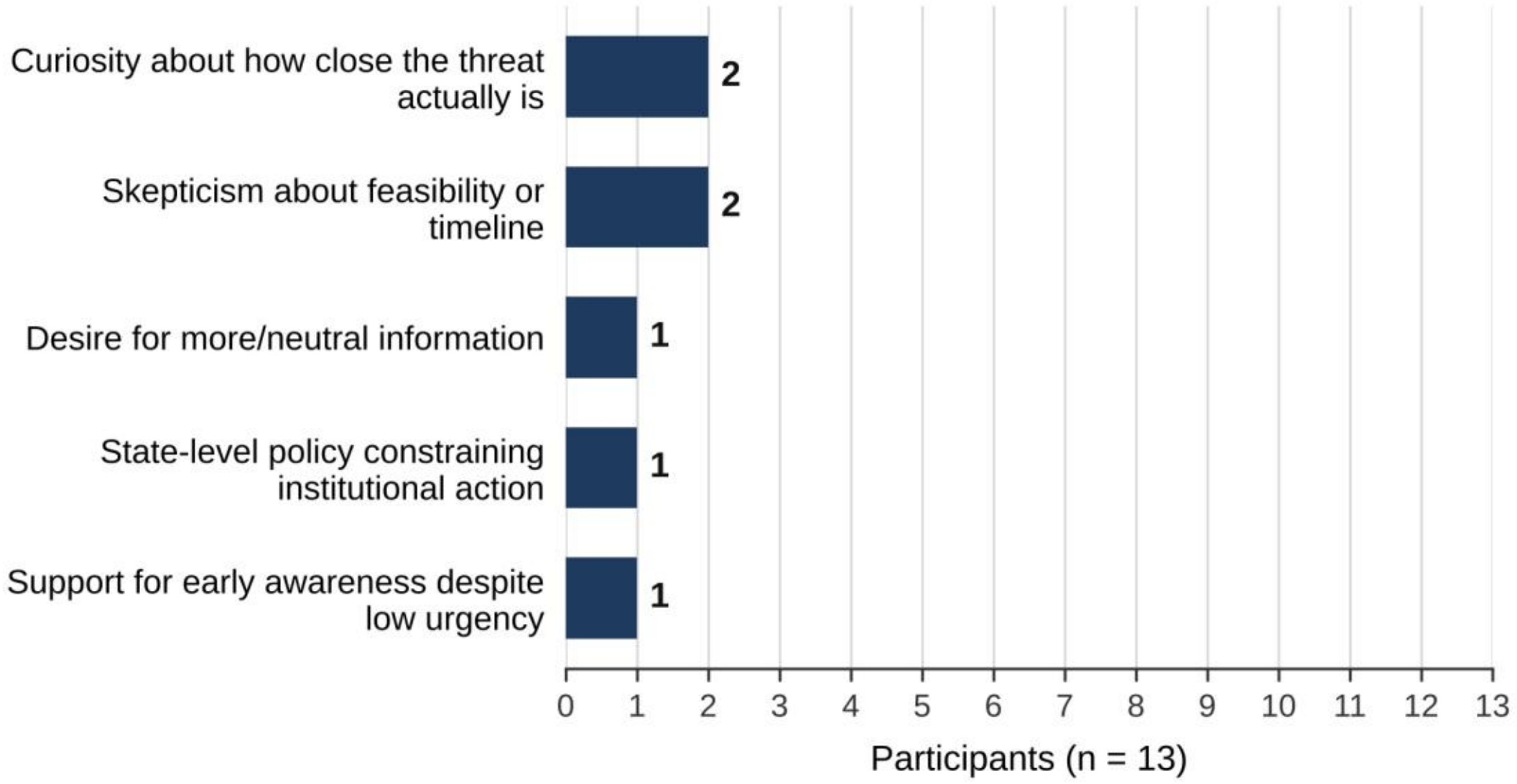

Figure 4. Additional participant comments on quantum cybersecurity

## Discussion

The findings of this study indicate that knowledge of quantum computing, quantum threats, and post-quantum cryptography is relatively thin and, where participants described its sources, was acquired informally, through discussions with colleagues, podcasts and popular press articles, or vendor documents. Self-rated familiarity was higher for the general concept of quantum computing than for its technical aspects or its implications for higher education. Higher education IT and cybersecurity leaders are generally comfortable with quantum computing but are less sure of what it means for their institutions. These findings broadly align with the industry survey conducted by the Ponemon Institute (2024) and the mixed-methods study by Cambridge Consultants (2025), which show widespread awareness of the quantum threat but limited preparation for addressing it. This study extends that pattern to a higher education IT population.

While participants did not deny the cryptographic risk posed by quantum technology, some questioned whether it was a relevant and pressing risk relative to existing threats such as phishing and ransomware. This finding may be partly attributable to the phenomena described by Slovic (1987) and Trope and Liberman (2010), in which risks that are unobservable, unfamiliar, or temporally distant are weighted less heavily than those that have already produced incidents. The absence of observable quantum incidents likely lowers the perceived threat. Technology threat avoidance theory offers a complementary reading. In its terms, the absence of observable incidents and the long time horizon lower the perceived susceptibility of the institution, and participants who judged phishing and ransomware to be more likely and more damaging were, in effect, comparing the quantum threat with others whose susceptibility and severity were easier to appraise (Liang and Xue, 2009). Low susceptibility before an incident is not unique to quantum threats: most employees in Leirmo and Mugurusi’s (2026a) case study had rated an attack very unlikely until one occurred. What differs here is that the incident that corrected their appraisal may never arrive in time. Some participants played both sides of the risk debate: they downplayed the immediate threat but noted that early awareness is nonetheless important, because major cryptographic transitions take years. This reasoning mirrors the logic of Mosca's (2018) inequality, even though participants did not directly note it, and suggests that the case for early preparation is intuitive to leaders once the lead time for migration is made explicit.

Participants reported low to moderate state anxiety when thinking about quantum threats. Few felt frightened or upset, but nervousness, indecision, and confusion were somewhat higher and varied more across participants. This pattern suggests that leaders' anxiety reflects uncertainty about what to do more than fear of the threat itself. In TTAT terms, indecision and confusion point to weak coping appraisal: leaders may not yet know which safeguards are effective, what they cost, or whether their institutions can carry them out, and unclear ownership and scarce skills are the conditions that Christiansen *et al.* (2023) identify as weakening coping appraisal for PQC. The pattern is also consistent with research on fear appeals, which finds that messages about a threat prompt action only when recipients also believe they can respond effectively (Witte, 1992; Witte and Allen, 2000). Messaging that emphasizes the danger of quantum computing without offering clear, actionable guidance is therefore unlikely to move this audience.

Awareness of NIST's standards and related federal directives was limited and, in some cases, imprecise. Some participants conflated post-quantum work with other compliance efforts, such as NIST 800-171, and others described only a general awareness without detail. Where awareness did exist, it often prompted action; one participant reported that the finalization of the first NIST standards made the issue feel less theoretical, and another noted that a published standard makes it easier for vendors to provide services. These accounts are consistent with institutional theory (Scott, 2005). The regulative pressure of federal mandates, such as the Office of Management and Budget (2026) memorandum and Executive Order 14412 (The White House, 2026), applies directly to federal agencies and reaches colleges and universities only indirectly, for example through the contractor rule that the order calls for, and neither instrument names higher education. Where the mandates do not apply directly, normative influences such as peer networks and professional associations, and mimetic influences such as the example of peer institutions (DiMaggio and Powell, 1983), may carry more weight, and these channels appear to be informal for post-quantum cryptography. Vendors fill part of this gap. Participants described them as a source of early signals, but also as a source of unease, with one describing reliance on “contract and prayer” and another asking for information from “a non-partial third party.” The sector currently lacks a trusted, neutral channel that translates federal standards into guidance for higher education.

Read through TTAT, these findings point to a possible boundary condition for the theory. TTAT was developed for threats that people can perceive and counter themselves and, as Leirmo and Mugurusi (2026a) note, to explain avoidance before an incident, not reactions to one. Their case studies extended it to coping and learning after an attack. Quantum threats to cryptography differ along another dimension, the type of technology (Table III). Embedded cryptography offers nothing to observe in daily operations, failure under harvest-now, decrypt-later may be silent or discovered late, and the safeguard is carried out largely by vendors and institutions, not by individual users. Our participants’ accounts fit this pattern. They accepted in principle that broken encryption would be serious, but a substantial minority doubted that it applied to their institutions now, and some relied on vendors to manage it. The “overblown” and “contract and prayer” responses resemble the distancing and wishful thinking that TTAT associates with emotion-focused coping, although we did not measure coping style. If this reading holds, perceived severity may remain intact while perceived susceptibility and coping appraisal remain unformed, and the experiential correction available after a conventional attack (Leirmo and Mugurusi, 2026a) may be unavailable. The December 2026 federal call suggests one possible substitute: for an invisible threat, the corrective event may be an authoritative public warning, not an incident, and whether such warnings raise susceptibility and coping appraisals among higher education leaders is an empirical question (Chan, 2026). We offer this as a proposition for testing, not a conclusion, because TTAT constructs were not measured and the sample is small.

**Table III. How features of cryptographic threats may bear on TTAT appraisals**

| Feature of cryptographic threats | Unlike phishing or ransomware | TTAT appraisal and likely effect | Illustrative quotation |
| --- | --- | --- | --- |
| Consequences are severe and widely understood | No difference | Perceived severity: accepted in principle | “anything retained is potentially subject to decryption” (P7) |
| Invisible in daily operations | Phishing is visible when a user acts on it | Perceived susceptibility: weakened | “really wasn’t even a thing until I got the study invitation from you guys” (P4) |
| Failure is silent or discovered late | An attack announces itself and prompts correction | Learning from experience: unavailable before the event | Experts “today still say it’s 10 years out” (P9) |
| Safeguard is carried out by vendors and institutions | Users act themselves, for example by not clicking a link | Self-efficacy: may shift to reliance on vendors (tentative) | “contract and prayer” (P5) |
| Cost is institutional and multi-year | The cost is a person’s own time and effort | Response cost: may shift to the institution (tentative) | “cryptographic transitions take years to complete” (P11) |

These findings have practical implications. Training and communication efforts should focus on what leaders say they lack, which is plain-language explanation of what the threat means for their institutions and what steps are reasonable to take now, and should avoid relying on alarm. In TTAT terms, such efforts would aim to strengthen coping appraisal, by making clear which safeguards work, what they cost, and how leaders can carry them out, rather than to raise threat appraisal alone. Prior work disagrees on whether emphasizing severity helps or harms coping, with some arguing that moderating severity messages reduces emotion-focused responses (Leirmo and Mugurusi, 2026a, 2026b). A six-person post-incident case study also suggests that knowledge of the incident response plan, peer communication about cybersecurity and self-efficacy may encourage problem-focused coping and learning (Leirmo and Mugurusi, 2026b). Whether these factors operate for an anticipated threat such as quantum computing is untested, but they suggest that PQC training could pair clear response plans with opportunities for peer exchange. Professional associations and sector bodies are well positioned to serve as the neutral third party participants requested. Policymakers should also consider whether guidance written for federal agencies should be extended or adapted for non-agency institutions, including community colleges and smaller institutions with limited technical staff.

Several limitations should be noted. The sample of 13 leaders is small, interviews were brief, and participants were recruited from public email addresses, so those who responded may differ from those who did not in their interest in the topic. The anxiety items were adapted from the STAI and have not been validated for this topic, and responses were given aloud to a researcher, which may have encouraged socially desirable answers. TTAT was not used to design the protocol and its constructs were not measured directly, so the interpretation offered here is suggestive. The boundary condition we propose is conceptual and has not been tested against other threat types. Themes were counted descriptively and cannot be generalized to all institutions. The study was cross-sectional and conducted in the summer of 2026, shortly after new federal mandates and before the December 2026 federal call described earlier, and awareness may shift quickly. Finally, the study includes only U.S. institutions.

Future research could use larger, representative surveys of higher education IT leaders to estimate how widespread these patterns are and to test whether awareness predicts planning and preparation, including direct measures of the threat and coping appraisals that TTAT specifies. Table III also yields testable expectations: that, for cryptographic threats, perceived severity will exceed perceived susceptibility, and that reliance on vendors will substitute for self-efficacy in coping appraisal, relative to conventional threats such as phishing. Such work could also test whether the links among coping style, awareness and learning observed after cyberattacks (Leirmo and Mugurusi, 2026a, b) extend to preparation for quantum threats. Comparisons between institution types could show whether research universities, community colleges, and smaller institutions differ in what they know and how they learn. Studies that evaluate specific training or communication interventions, and longitudinal work that follows how awareness changes as migration deadlines approach and after public warnings such as the December 2026 call, would also help determine how best to support leaders through the transition.

## Conclusion

This interview study of 13 higher education IT and cybersecurity leaders suggests that awareness of post-quantum cryptography in the sector is real but shallow. Leaders' knowledge was thin, the sources they described were informal, and several first engaged with the topic through this study. Most did not deny the cryptographic risk, but some questioned its relevance relative to current threats or saw it as a distant concern. Anxiety was low to moderate and took the form of uncertainty (nervousness, indecision, and confusion) more than fear. Awareness of NIST's standards and of federal directives was limited and sometimes imprecise.

Taken together with institutional theory, technology adoption research, and technology threat avoidance theory, these findings point to a communication problem more than a motivation problem. Leaders appear to lack a trusted, neutral source that explains what federal standards and mandates mean for colleges and universities and what steps are reasonable now. Training and communication that offer clear next steps, delivered through channels leaders already trust and not through alarm, are therefore likely to serve this audience better. Read through TTAT, the findings also suggest that threats which are invisible and may give no warning incident, such as the quantum threat to cryptography, could mark a boundary condition for the theory, a proposition that future work should test. Because the sample is small and exploratory, these conclusions are a baseline, and larger surveys and intervention studies are needed to test them.

# Appendix. Interview Protocol

## Preamble:

Thank you for agreeing to participate. We are going to ask about 12 questions today. These questions center on the topics of (read the bolded headings). You are free to stop your participation at any time without penalty. May we record you?

This paper reports on three sets of interview items:

## 1. Awareness and Understanding of Post-Quantum Threats

- How familiar are you with post-quantum cryptography, and how did you come to learn about it?
- In your own words, how would you describe the threat that quantum computing poses to your institution's data and systems?

## 2. State Anxiety (STAI Scale)

When thinking about the topic of “quantum threats” how strongly do you feel each of the following on a scale of 1 to 4, with 1 being not at all and 4 being very strongly.

- I feel calm.
- I feel secure.
- I feel tense.
- I feel upset.
- I feel comfortable.
- I feel frightened.
- I feel nervous.
- I feel indecisive.
- I feel confused.
- I feel steady.

## 3. External Pressures and the Path Forward

- Are you aware of NIST's post-quantum cryptography standardization efforts or federal directives related to quantum security? How has that shaped your thinking, if at all?

## Last Question

- Additional comments/questions?